\documentclass[%
 reprint,
 amsmath,amssymb,
 aps, superscriptaddress
]{revtex4-2}

\usepackage{orcidlink}
\usepackage{graphicx}
\usepackage{dcolumn}
\usepackage{bm}

\usepackage{xcolor}
\usepackage{hyperref}
\hypersetup{colorlinks=true, linkcolor=blue, citecolor=blue, urlcolor=blue}
\usepackage{array}
\usepackage{ulem}

\newcommand{\remi}[1]{\textbf{\color{magenta} RA: #1}}

\begin{document}

\preprint{APS/123-QED}

\title{Electronic Properties, Energetics, and Migration of Neutral $180^\circ$ Domain Walls in Al\textsubscript{1-x}Sc\textsubscript{x}N}

\author{Atanu Paul\,\orcidlink{0009-0000-1520-4725}}
\email[Corresponding author: ]{atanup@uark.edu}
\affiliation{Smart Ferroic Materials Center, Arkansas Materials Institute and Department of Physics, \href{https://ror.org/05jbt9m15}{University of Arkansas}, Fayetteville, Arkansas 72701, USA}

\author{Laurent Bellaiche\,\orcidlink{0000-0002-6181-2024}}
\affiliation{Smart Ferroic Materials Center, Arkansas Materials Institute and Department of Physics, \href{https://ror.org/05jbt9m15}{University of Arkansas}, Fayetteville, Arkansas 72701, USA}
\affiliation{Department of Materials Science and Engineering, \href{https://ror.org/04mhzgx49}{Tel Aviv University}, Ramat Aviv, Tel Aviv 6997801, Israel}%

\author{R\'{e}mi Arras\,\orcidlink{0000-0001-6652-0576}}
 \affiliation{
\href{https://ror.org/01ahyrz84}{Université de Toulouse}, CNRS, \href{https://ror.org/03kwnqq69}{CEMES}, Toulouse, France}%

\author{Charles Paillard\,\orcidlink{0000-0002-3337-2295}}
\email[Corresponding author: ]{paillard@uark.edu}
\affiliation{Smart Ferroic Materials Center, Arkansas Materials Institute and Department of Physics, \href{https://ror.org/05jbt9m15}{University of Arkansas}, Fayetteville, Arkansas 72701, USA}



\date{\today}

\begin{abstract}
Domain walls (DWs) in ferroelectric materials can exhibit structural and electronic properties distinct from those of their monodomain counterparts, offering opportunities for additional functionality control. Here, we employ first-principles calculations to investigate the energetics, electronic properties, and migration of DWs in wurtzite-Al\textsubscript{1-x}Sc\textsubscript{x}N over a range of Sc concentrations. Our results show that Sc incorporation reduces the energies of both $(10\bar{1}0)$- and $(11\bar{2}0)$-oriented DWs, with the latter remaining energetically less favorable. It also reduces the band gap of the monodomain structure and the formation of DWs produces an additional band-gap reduction. The DW migration barrier is further found to decrease with the increase of Sc concentration. The migration proceeds through sequential switching of Al/Sc-N chains aligned along the polar direction, generating multiple metastable configurations. The switching barrier of an individual chain decreases with the increase of Sc content within that chain, highlighting the role of local chemical composition in determining the switching behavior. These findings provide insights into the interplay between chemical composition, local structural distortions, DW energetics and electronic properties, while suggesting opportunities for exploring multilevel polarization switching and neuromorphic functionalities in Al\textsubscript{1-x}Sc\textsubscript{x}N.
\end{abstract}

\maketitle


\section{Introduction}

The discovery of ferroelectricity in wurtzite (WZ) Al\textsubscript{1-x}Sc\textsubscript{x}N has opened new opportunities for integrating ferroelectric functionality with semiconductor technologies~\cite{AlSCN_switch, FE_Next}. Al\textsubscript{1-x}Sc\textsubscript{x}N has several attractive properties, including large polarization, a tunable band gap with composition, high thermal stability, moderate deposition temperatures, and good polarization retention~\cite{Amano_2020, band_Gap_Engi, RevModPhys.87.1139, RevModPhys.87.1119, Liu2026, Thermal_Conduct, tejerina2026}. These properties make Al\textsubscript{1-x}Sc\textsubscript{x}N a promising material for next-generation nonvolatile memories, ferroelectric field-effect transistors, and other electronic devices~\cite{Kim2023, Lu, acsaelm_chen, ZHAO201514, Georg}.

Despite these advantages, the large coercive field, $E_{c}$, required for the polarization switching in thinner films remains a challenge in Al\textsubscript{1-x}Sc\textsubscript{x}N for practical devices~\cite{Gund2021TowardsRT,yazawa,Wang}. In applications such as nonvolatile memories and ferroelectric field-effect transistors, a high switching field can increase the operating voltage of ferroelectric devices and may limit the scalability, efficiency, and long-term reliability~\cite{kim, Chen_2024}. Therefore, understanding the microscopic mechanisms involved in polarization switching is important for understanding and controlling $E_{c}$ in Al\textsubscript{1-x}Sc\textsubscript{x}N.

At the microscopic level, polarization switching can proceed through different pathways in Al\textsubscript{1-x}Sc\textsubscript{x}N. In the case of coherent or collective switching, a large region of the crystal undergoes polarization reversal simultaneously through a nonpolar intermediate state~\cite{Gorai}. Such a process requires many structural units to overcome the switching barrier at the same time and becomes increasingly unfavorable as the switching volume increases~\cite{s8qs-nnzg}. Alternatively, switching can occur through nucleations of  reversed polarization domains followed by domain-wall (DW) propagation, where polarization reverses locally through column-by-column switching~\cite{2qs8-yxmr,s8qs-nnzg,lfdh-86x6}. In this domain-mediated pathway, only a localized region near the DW needs to undergo the atomic rearrangements associated with switching at a given time. Domain formation can therefore provide an energetically more favorable pathway for polarization reversal than coherent switching. In particular, experimental studies have provided direct evidence for the formation and stability of ferroelectric DWs in wurtzite nitride ferroelectrics, including Al\textsubscript{1-x}Sc\textsubscript{x}N and related materials~\cite{science.adh7670, advs.202302296, Wang2025}.

The structure and mobility of DWs are determined by their local atomic environment, including atomic bonding, strain, defects, and chemical disorder. In particular, Sc alloying introduces local chemical and structural variations that can modify the DW energy landscape and migration pathways of Al\textsubscript{1-x}Sc\textsubscript{x}N.
These local structural changes can also alter the electronic structure near the DW, potentially leading to electronic properties that differ from those of the surrounding monodomain (MD) regions. Such DW-induced modifications are particularly relevant in Al\textsubscript{1-x}Sc\textsubscript{x}N, where the band gap itself can be tuned through Sc alloying~\cite{tejerina2026}, and is an important material parameter for semiconductor and ferroelectric-device applications~\cite{band_Gap_Engi}. Understanding how Sc concentration and the local DW environment modify the electronic structure therefore provides an additional perspective on the microscopic role of DWs in Al\textsubscript{1-x}Sc\textsubscript{x}N, which have been identified as stress or strain relief centers~\cite{s8qs-nnzg,Jiang2019}, with potential applications in nanoelectronic and memristor-based neuromorphic computing~\cite{DW_memo, DW_nano, gregg}.

Once a reversed domain is nucleated, further polarization reversal requires the DW to migrate through the crystal. The energy cost associated with this migration, together with the barrier for domain nucleation, can therefore contribute directly to the coercive field. Understanding DW energetics and migration is thus not only important for characterizing the switched state but may also provide a microscopic route towards engineering the coercive field of Al\textsubscript{1-x}Sc\textsubscript{x}N.

In this work, we systematically examine the evolution of DW energy with Sc concentration over the range from $x = 0.00$ to $0.45$, while investigating the electronic properties and atomic-scale pathways associated with DW migration over the range from $x = 0.00$ to $0.35$ in WZ-Al\textsubscript{1-x}Sc\textsubscript{x}N. By connecting the local chemical environment, structural relaxation, DW energetics, and migration barriers, we establish a microscopic picture of how Sc alloying modifies DW structures, electronic properties, and motion in Al\textsubscript{1-x}Sc\textsubscript{x}N. These results provide microscopic insight into the role of DW propagation in ferroelectric switching and may guide for tuning the domain-wall dynamics, electronic properties, and the coercive field $E_{c}$ of WZ ferroelectrics.

\section{Structures and Method}

We constructed special quasi-random structures (SQSs)~\cite{SQS} of Al$_{1-x}$Sc$_{x}$N ($x$ = 0.00 to 0.45) using the alloy theoretic automated toolkit (\textsc{Atat})~\cite{Atat_ref}. We focus on charge neutral DWs whose plane contains the polarization axis, $i.e.$ \((10\bar{1}0)\) and \((11\bar{2}0)\)-oriented DWs. For the \((10\bar{1}0)\)-oriented DW, we used a \(10\times4\times3\) supercell containing 480 atoms of WZ Al$_{1-x}$Sc$_x$N. A schematic of the \((10\bar{1}0)\)-oriented DW is shown in Fig.~\ref{Fig1} (a), and the DW region is quantified by the up- and down-polarized domains, as shown in the layer-resolved local polarization profile as a function of distance from one of the DW for the lowest-energy DW structure at $x = 0.30$ in Fig.~\ref{Fig1}(b). For the \((11\bar{2}0)\)-oriented DW, we used a supercell containing 320 atoms and generated SQS structures for the selected Sc concentrations considered in this work (a schematic of the \((11\bar{2}0)\)-oriented DW is shown in Supplemental Material (SM)~\cite{SM}). Since these SQS structures contain random distributions of Sc atoms, we considered ten different possible DW positions for each Sc concentration and each DW orientation.

Density functional theory (DFT) calculations were performed using the Vienna Ab initio Simulation Package (VASP)~\cite{VASP1,VASP2} with the Perdew-Burke-Ernzerhof (PBE)~\cite{PBE} exchange-correlation functional. A plane-wave energy cutoff of 520~eV was used. Energy was converged below $10^{-7}$~eV during the electronic self-consistent field cycles. For each Sc concentration, the lattice vectors and atomic positions of the MD structures were fully relaxed. The resulting lattice vectors were then used to construct the corresponding DW structure and kept fixed during the DW calculations (see Fig.~S3 in ~\cite{SM}). The atomic positions were relaxed until the forces on each atom were smaller than 0.005~eV/\AA. For the calculations on \((10\bar{1}0)\)- and \((11\bar{2}0)\)-oriented DW, we used \(\Gamma\)-centered \(k\)-point meshes of \(1\times2\times1\) and \(1\times2\times2\), respectively.

For the calculation of the Born effective charges, we generated smaller SQS structures containing 48 atoms using the same SQS method for each considered Sc concentration. The Born effective charges obtained from these structures were averaged to obtain the effective Born charge of each atomic species at each Sc concentration (see Fig.~S6)~\cite{SM}. These averaged Born effective charges were then used to calculate the polarization of the domain-wall structures. In addition to the Al$_{1-x}$Sc$_x$N SQS structures, we considered pure AlN in its WZ phase and in a five-fold coordinated non-polar hexagonal phase denoted HX (that is nonpolar) ~\cite{PhysRevB.66.201203, Peng, tejerina2026}. We also considered pure ScN in its nonpolar HX phase and in a restricted WZ phase. Because WZ ScN is not a stable structure, we constrained the \(c/a\) ratio to 1.6 to obtain this restricted WZ structure. Hereafter, we refer to this structure as \(r\)-WZ ScN.


The hexagonal WZ structure is characterized by the axial ratio, $c/a$, and the internal structural parameter, $u$. For the fourfold-coordinated WZ structure, equating the axial bond length to the three equivalent inclined bond lengths of the tetrahedral unit gives
\begin{equation}
\frac{c}{a}=\frac{1}{\sqrt{3\left(u-\frac{1}{4}\right)}}.
\end{equation}
For an ideal WZ structure, $c/a=\sqrt{8/3}\approx 1.633$, corresponding to $u=0.375$. In real WZ materials, however, both $c/a$ and $u$ can deviate from their ideal values. The parameter $u_{\mathrm{shift}}$ (which is defined as $0.5 - u$) is associated with the relative polar displacement of the cation and N sublattices along the $c$-axis. In the HX phase, the $u$ value becomes 0.5, restoring inversion symmetry and giving rise to a nonpolar structure with fivefold coordination. This automatically yields a smaller $c/a$ ratio in the HX structure than that of the WZ structure.

The minimum-energy path associated with domain-wall migration by one primitive unit cell was calculated using the climbing-image nudged elastic band (CI-NEB) method, as implemented in VASP-VTST through the Transition State Tools developed by the Henkelman group~\cite{clneb}. The CI-NEB calculations were performed using the \(10\times4\times3\) supercell containing 480 atoms. Because of the high computational cost of these calculations, a \(1\times1\times1\) \(k\)-point mesh was used. We verified that the energy differences between the structures calculated using the $1\times2\times1$ and $1\times1\times1$ $k$-point meshes are negligible for the 480-atom supercell.

\section{Results}
\subsection{DW Energy}
\begin{figure}[b]
\includegraphics[width=8.4cm]{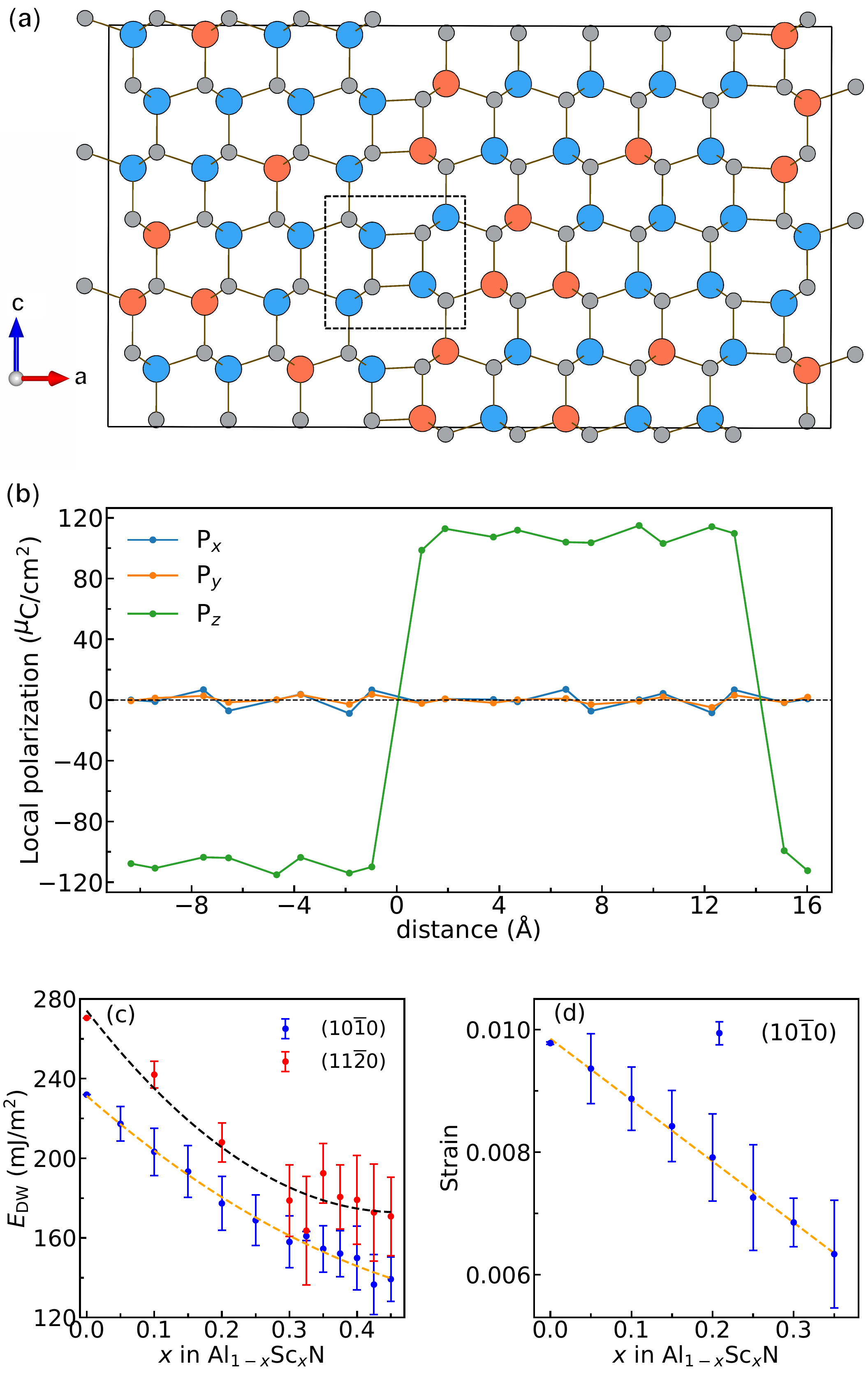}
\caption{(a) Schematic of a Al\textsubscript{1-x}Sc\textsubscript{x}N-\((10\bar{1}0)\)-oriented DW structure projected along the $b$-axis. Al, Sc, and N: blue, orange, and gray circles, respectively. The dotted box denotes the projected view of the $\beta$-BeO-like structure~\cite{BeO_struc}. (b) Local polarization of each layer parallel to the \((10\bar{1}0)\)-oriented DW structure as a function of distance from the DW center for $x$ = 0.30. (c) Domain wall energy ($E_{DW}$) with Sc-concentration for the considered DW orientation. (b) Total internal strain with Sc-concentration. Dotted lines represent the quadratic (c) and linear (d) fits.
\label{Fig1}}
\end{figure}

We first calculated the energy cost associated with the formation of domain-wall structures with DW planes orientation along \((10\bar{1}0)\) and \((11\bar{2}0)\). A local configuration of a \((10\bar{1}0)\) DW cell is represented in Fig.~\ref{Fig1}(a), while the estimation of the layer-by-layer polarization profile in Fig.~\ref{Fig1}(b) indicates a rather sharp domain wall, extending over 2-4 unit cells (\textit{i.e.} about 2-4~\AA~wide), even at large concentration $x=0.30$. The DW energy was calculated as the energy difference between the DW structure and the corresponding monodomain structure, normalized by twice the DW area ($A_{\mathrm{DW}}$),
\begin{equation}
E_{\mathrm{DW}}=\frac{E_{\mathrm{DW}}-E_{\mathrm{MD}}}{2A_{\mathrm{DW}}}
\end{equation}
where the factor of 2 accounts for the two DWs present in the simulation cell. For each Sc concentration, ten distinct DW positions were considered, and the calculated DW energies were averaged over these ten configurations.

As shown in Fig.~\ref{Fig1} (c), the DW energy decreases systematically when increasing the Sc concentration up to the maximum value we considered \(x\sim0.45\) for both DW orientations. The reduction in DW energy indicates that Sc incorporation progressively lowers the energy cost associated with the DW formation. This behavior can be understood in terms of the different energetic preferences of AlN and ScN for the WZ and HX structures. In pure AlN, the WZ phase is lower in energy than the nonpolar HX phase by $\sim$ 220~meV/f.u. (where f.u. denotes formula unit), whereas for ScN, the HX phase is lower in energy than the (unstable) $r$-WZ phase by $\sim$ 240~meV/f.u. At the DW, the local bonding nature deviates from the pure WZ nature to HX-like bonding. Therefore, for pure AlN, the DW energy is the highest among the compositions considered because AlN strongly favors the WZ structure over the HX phase. With increasing Sc concentration, the probability of finding Sc atoms within the DW region increases, making the HX-like bonding at the DW more favorable, meanwhile the cost of domains which constrain Sc in a WZ-like coordination increases. As a result, the energy cost of forming the DW gradually decreases, leading to a reduction in the DW energy with increasing Sc concentration.
In addition, the DW energy of the \((11\bar{2}0)\)-oriented DW is consistently higher than that of the \((10\bar{1}0)\)-oriented DW over the entire range of Sc concentrations considered here. Consistently, \((10\bar{1}0)\)-oriented DWs represent majority of the neutral domain walls reported in  the experimental literature~\cite{science.adh7670, Liu2025, Fichtner2025}.
Therefore, the \((10\bar{1}0)\)-oriented DW, which is energetically more favorable, is considered in the remainder of this work to elucidate the microscopic origin of the Sc-dependent DW energetics, electronic structure and migration behavior. 

To understand the structural origin of the reduction in DW energy, we next examined the local structural distortion associated with DW formation. In particular, we quantified the internal volumetric distortion of the cation sublattice by comparing the Wigner-Seitz (WS) volume centered at each Al/Sc site in the DW structure with that of the corresponding monodomain (MD) structure. The WS volume provides a local measure of how the atomic environment surrounding each cation changes upon formation of the DW. For a given layer \(l\) parallel to the DW, the total WS volume of the cation sites was calculated separately for the DW and MD structures as
\begin{equation}
V_l^{\mathrm{DW}} = \sum_i V_i^{\mathrm{WS,DW}},
\end{equation}
and
\begin{equation}
V_l^{\mathrm{MD}} = \sum_i V_i^{\mathrm{WS,MD}},
\end{equation}
respectively, where \(V_i^{\mathrm{WS,DW}}\) and \(V_i^{\mathrm{WS,MD}}\) denote the WS volumes centered at the individual Al/Sc sites $i$ belonging to the $l$-th atomic plane in the DW and the corresponding MD structures, respectively. The layer-resolved volumetric strain was then defined as the relative magnitude of the change in the total WS volume,
\begin{equation}
\varepsilon_l =
\frac{\left|V_l^{\mathrm{DW}} - V_l^{\mathrm{MD}}\right|}
{V_l^{\mathrm{MD}}}.
\end{equation}
Here, the absolute value is used to quantify the magnitude of the local volumetric distortion, independent of whether the local volume increases or decreases upon DW formation. This definition therefore avoids cancellation between regions undergoing expansion and contraction.

To characterize the overall internal volumetric distortion associated with the DW, we calculated the root-mean-square (RMS) strain over all layers,
\begin{equation}
\varepsilon_{\mathrm{Total}} =
\sqrt{\frac{1}{l_{\mathrm{max}}}
\sum_{l=1}^{l_{\mathrm{max}}}\varepsilon_l^2},
\end{equation}
where \(l_{\mathrm{max}}\) is the maximum number of layers in the structure. In the present \(10\times4\times3\) supercell, the DW structure contains \(l_{\mathrm{max}}=20\) layers along the direction normal to the  \((10\bar{1}0)\) DW plane (see Fig.~\ref{Fig1} (a)). 
The total volumetric strain reported corresponds to the average over the ten different DW configurations, which accounts for the configurational dependence of the local structural distortion.

\begin{figure}[b]
\includegraphics[width=3.3in]{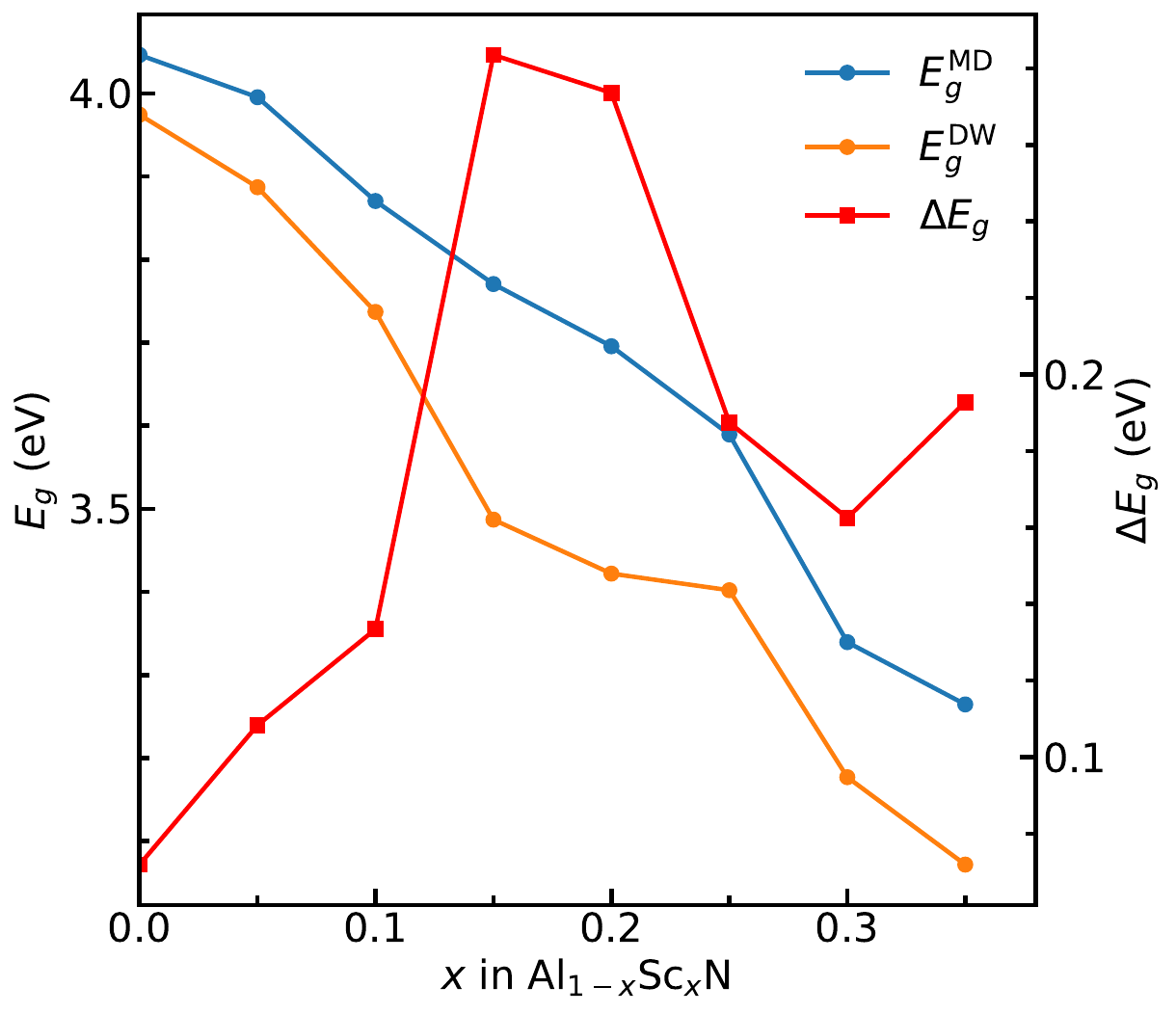}
\caption{(right axis) Band gap as a function of Sc-concentration in MD and DW structures. (left axis) Band gap difference between the MD and DW structures, $\Delta E_g$. \label{Fig2}}
\end{figure}

As shown in Fig.~\ref{Fig1}(d), the total internal volumetric strain decreases systematically with increasing Sc concentration, following a similar overall trend as the DW energy. Thus, the decrease in DW energy with Sc concentration is accompanied by a decrease in the local volumetric distortion needed to accommodate the DW. This correlation suggests that Sc incorporation changes the local structure in a way that allows the lattice to accommodate the polarization reversal with less structural distortion, perhaps because the c/a and $u$ parameter of the MD are smaller with increasing Sc concentration~\cite{tejerina2026,SM}. As a result, the structural energy cost of forming the DW decreases with increasing Sc concentration.

To further understand the decrease in the total internal volumetric strain, we separated the strain into contributions from the Al and Sc sublattices. As shown in the SM~\cite{SM}, the decrease in the total internal volumetric strain with increasing Sc concentration is mainly due to the Al sublattice, which shows a similar monotonic decrease in its volumetric strain. In contrast, the Sc sublattice does not show a similar systematic trend with concentration considered here. These results indicate that Sc incorporation mainly changes the local structural environment of the Al sublattice, leading to a gradual reduction in the volumetric distortion of the Al-centered local environments at the DW. Thus, although the Sc atoms themselves do not show a systematic decrease in their local volumetric strain, their presence appears to help the lattice accommodate the DW more easily, mainly through reduced distortion of the surrounding Al sublattice. 


\subsection{Band Gap and Electronic Structure}

\begin{figure}[b]
\includegraphics[width=8.5cm]{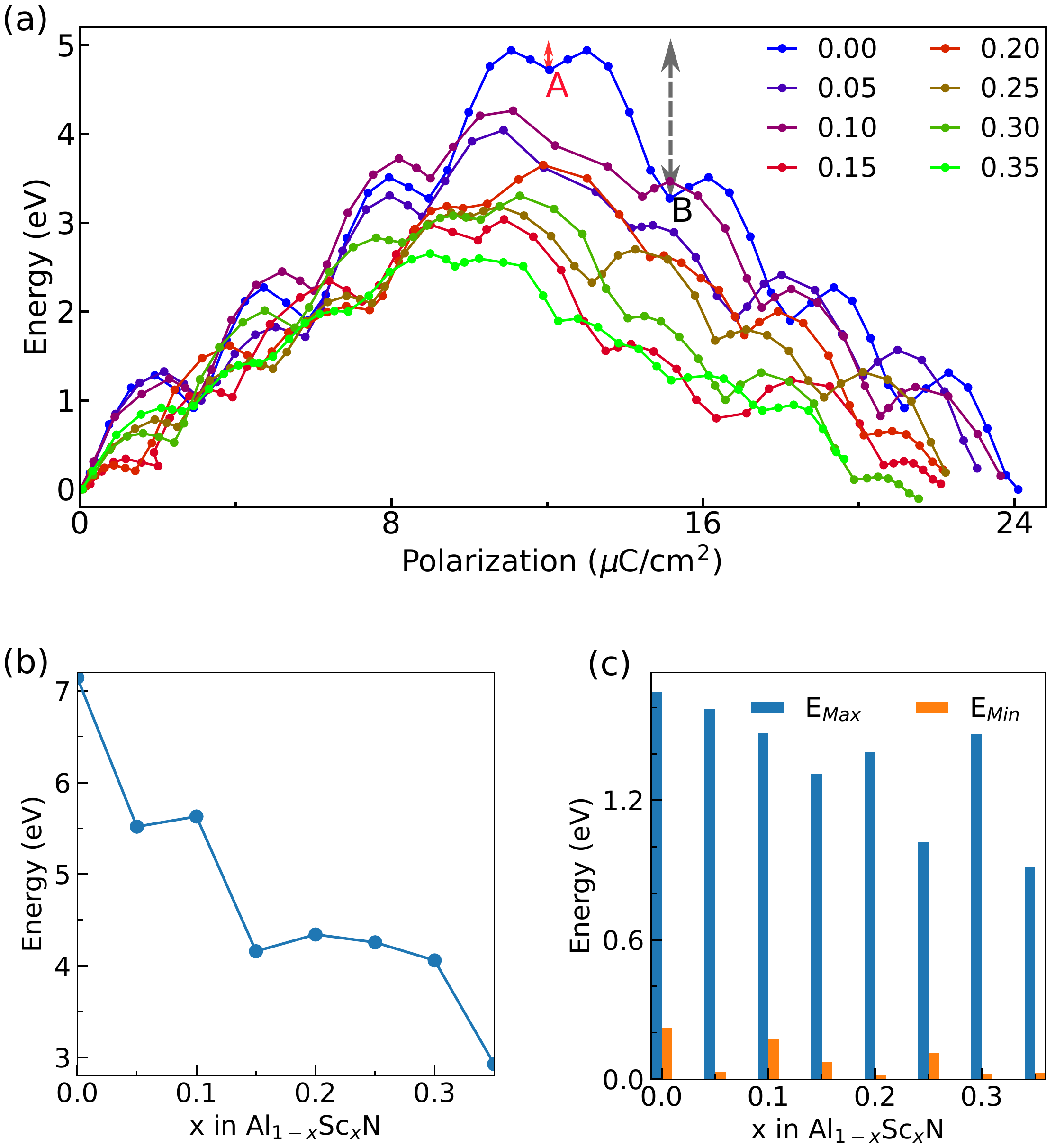}
\caption{Al\textsubscript{1-x}Sc\textsubscript{x}N: (a) CI-NEB switching energy barrier as a function of unit-cell polarization during domain-wall (DW) migration by one unit along the $a$-axis (a schematic of the DW-migration is shown in SM~\cite{SM}). The switching energy barriers between points A and B are indicated by red and black arrows, corresponding to forward and backward switching, respectively. (b) Total energy barrier as a function of Sc concentration during DW migration as the polarization increases from zero to its maximum value in (a). (c) Maximum ($E_{\mathrm{Max}}$) and minimum ($E_{\mathrm{Min}}$) energy barriers of individual chains during DW migration as a function of Sc concentration. \label{Fig3}}
\end{figure}


\begin{figure}[b]
\includegraphics[width=5.4cm]{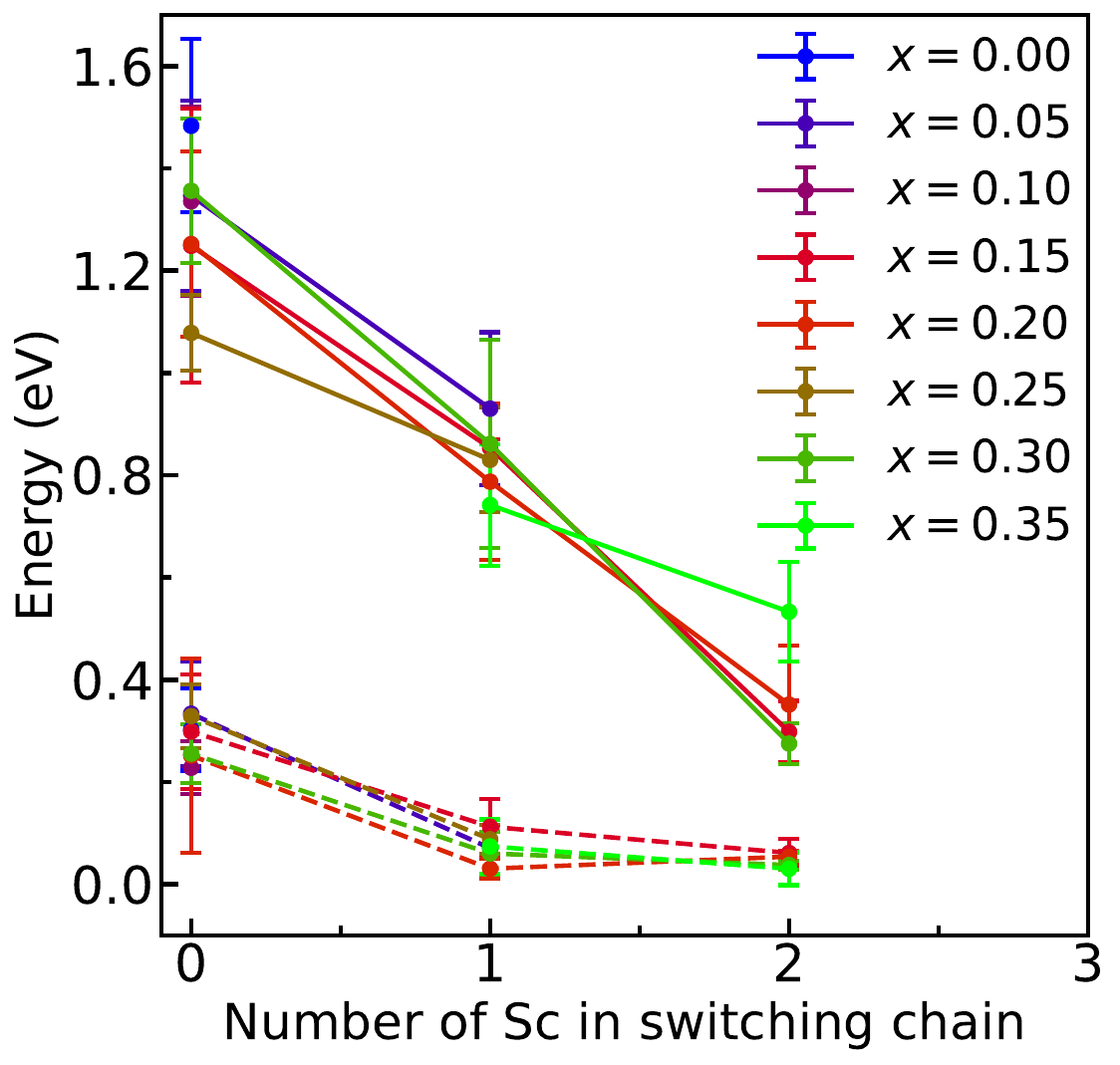}
\caption{Al\textsubscript{1-x}Sc\textsubscript{x}N: Energy barrier associated with the switching of individual chains as a function of the number of Sc sites in each chain for different Sc concentrations. The solid and dotted curves represent the higher and lower energy barriers, respectively, considering forward and backward switching. \label{Fig4}}
\end{figure}

We next examine the role of Sc incorporation on the electronic band gap of the corresponding MD and DW structures as a function of Sc concentration (see Fig.~\ref{Fig2}). For each Sc concentration, the band gap of the DW structure is obtained after averaging the band gaps of the ten different DW structures. In the MD structure, the band gap systematically decreases with the increasing of Sc concentration as consistent with previous reports~\cite{1.4824179, Wang_2023}. At each Sc concentration, the formation of a DW further reduces the band gap compared to the corresponding MD structure~\cite{d5tc02770e}. A moderate reduction of the bandgap of 0.07~eV is recorded in the DW structure for the pure AlN (smaller than the previously reported value of 0.2~eV using PBESol~\cite{Naudin2026}). As the scandium content increases, the DW-related bandgap reduction becomes larger, with a maximum difference of 0.28~eV at $x=0.15$. It should be remembered that PBE underestimates the band gap of AlN and ScN~\cite{acs.jctc.5c01703,PhysRevB.91.045104}. However, we believe that PBE should give a qualitative description of the band gap of the monodomain and the domain wall structure of Al\textsubscript{1-x}Sc\textsubscript{x}N.

The decrease in the band gap of the MD Al\textsubscript{1-x}Sc\textsubscript{x}N structures with increasing Sc concentration can be understood by comparing the band gaps of pure AlN and ScN in their WZ and HX phases. The band gap of pure AlN in the WZ phase is 4.07 eV, which is higher than that of the $r$-WZ ScN structure, 2.82 eV. Similarly, the band gap of HX AlN is 3.28 eV, while that of HX ScN is only 0.36 eV. As the Sc concentration increases, the WZ structure of Al\textsubscript{1-x}Sc\textsubscript{x}N progressively evolves toward an HX-like structural environment, as reflected by the decrease in the $c/a$ ratio and polarization with increasing Sc concentration~\cite{SM}. Therefore, the systematic reduction of the band gap in the MD structures with increasing Sc concentration can be attributed to both Sc substitution and the accompanying structural evolution toward an HX-like configuration.

The additional reduction in the band gap upon DW formation, as seen in Fig.~\ref{Fig2}, 
can be understood from the distinct local structural environment in the DW. The DW separates regions with opposite polarization, and the local atomic arrangement at the DW  resembles a $\beta$-BeO phase (see Fig.~\ref{Fig1} (a))~\cite{BeO_struc,BeO, BeO_1}.
In particular, one of the Al/Sc--N bond angles at the DW approaches 90 degree, indicating a substantial deviation from the tetrahedral bonding geometry of WZ. Locally, these 90 degree bond angles mimic bond angles found in the HX structure. Because HX ScN has a band gap much smaller than that of HX AlN, the presence of Sc in this HX-like DW environment can further lower the bandgap. Thus, the combined effects of Sc incorporation and the locally HX-like structural environment at the DW are the root cause of the local decrease of the bandgap at the DW.

Looking in more detail at the density of states (DOS) projected onto the DW and MD regions separately for the DW structures for selected Sc concentrations ($x$ = 0.00, 0.10, 0.20, and 0.30) in Fig.~S7 in ~\cite{SM}, we show that the band gap reduction at the DW is primarily driven by an upward shift of the VBM at the DW compared to the MD. The charge density associated with the VBM (see Fig.~S8 in ~\cite{SM}, for the case $x=0.30$) clearly evidences that the VBM corresponds to electronic states confined to the DW. In contrast, except for intermediate concentrations $x=0.15-0.20$, the CBM is mainly localized in the domains.

\subsection{DW migration}
Next, we examine the effect of Sc concentration on the migration of the \((10\bar{1}0)\)-oriented DW by one primitive unit cell along the [\(10\bar{1}0\)] direction (see Fig. S4 in the SM~\cite{SM}). To capture this process, we first construct a configuration containing equal volumes of up- and down-polarized domains, resulting in zero net polarization, in the 10$\times$4$\times$3 supercell. This configuration is used as the initial state for the climbing-image nudged elastic band (CI-NEB) calculations (see Fig. S4 (a) in the SM~\cite{SM}). It contains eight Al/Sc–N chains, all oriented along the same polarization direction and located within the up-polarized domain adjacent to the DW regions. We describe DW migration in terms of the sequential switching of these eight chains. As these chains switch from up- to down-polarized orientations, the relative number of upward polarized and downward polarized chains changes, leading to a progressive increase in the net polarization of the supercell (see Fig. S4 (b) in the SM~\cite{SM}). The resulting minimum-energy path, together with the polarization at each intermediate configuration, are plotted for different Sc concentrations in Fig.~\ref{Fig3}(a). Each minimum-energy path for a given Sc concentration consists of a series of local minima and local energy barriers. Each local minimum corresponds to a relaxed intermediate configuration after an individual chain has switched, while each local barrier represents the energy required to switch between two neighboring minima. As the number of switching chains increase, the total polarization also increases, while the maximum polarization value decreases with the increase of the Sc concentrations in this DW migration (see Fig.~\ref{Fig3}(a)).       

Next, we extract the total energy barrier for the DW migration process by summing the individual switch barriers of each chain for a given Sc concentration. The total migration barrier decreases with the increasing of Sc concentration (see Fig.~\ref{Fig3} (b)), although a nonmonotonic behavior is observed because of the specific arrangement of Sc atoms in the considered SQS structures. We also extract the maximum and minimum value of the energy barriers encountered by individual chains while switching in the DW migration, as plotted with respect to the Sc concentrations (see Fig.~\ref{Fig3} (c)). These values show a decreasing trend with the Sc concentration, although they also show nonmonotonic nature associated with the specific SQS structure.

To further investigate the preferential nature of the switching of individual chains during the DW migration, we extract the energy barrier associated with the switching of each individual chain and correlate it with the local Al/Sc composition of the chain. Each chain contains three Al/Sc sites in the present supercell, allowing several distinct local chemical environments. We define the switch energy barriers for each individual chain by considering both forward and backward switching. These two energy barriers correspond to the transitions between states A and B, as illustrated in Fig.~\ref{Fig3}(a). Thus, each chain has a higher and a lower switching barrier depending on the forward and backward switching. In the DW migration, the calculated higher and lower switching energy barriers as a function of the number of Sc sites in that particular chain for all Sc concentrations are shown in Fig.~\ref{Fig4}. We find that the chain-switching barrier depends strongly on the local Sc content: chains containing more Al sites exhibit higher switching barriers, whereas chains containing more Sc sites exhibit lower barriers. This demonstrates that the migration barrier is governed not only by the overall Sc concentration but also by the local chemical environment encountered by the moving DW. 

In pure AlN, the equivalent Al--N chains have the same local chemical environment (each Al--N chain has three neighboring Al--N chains) and therefore exhibit comparable switching barriers. In contrast, Sc alloying breaks this local equivalence by introducing chemically distinct chains with different switching barriers. Consequently, as the DW propagates through Al\textsubscript{1-x}Sc\textsubscript{x}N, different chains can switch with different energetic costs. Sc-rich chains provide locally lower-barrier pathways, whereas Al-rich chains present higher barriers. This chemical dissimilarity, through its effect on the local switching barriers, provides microscopic insight into the DW migration in Al$_{1-x}$Sc$_x$N.


\section{Conclusions}
In conclusion, we have performed first-principles calculations using the PBE functional to investigate the energetics, electronic properties, and migration of DWs in WZ-Al$_{1-x}$Sc$_x$N over the considered range of Sc concentrations. Our results show that Sc incorporation reduces the DW energies of both DW orientations ($(10\bar{1}0)$ and $(11\bar{2}0)$). However, the $(11\bar{2}0)$-oriented DWs have higher energies than the $(10\bar{1}0)$-oriented DWs over the considered range of Sc concentrations. The reduction in DW energy also becomes progressively smaller at higher Sc concentrations. For the $(10\bar{1}0)$-oriented DW, the energy decreases from approximately 230 mJ/m$^2$ in AlN to 150 mJ/m$^2$ at $x=0.45$. For the $(11\bar{2}0)$-oriented DW, it decreases from approximately 270 mJ/m$^2$ to 180 mJ/m$^2$ over the same composition range. This systematic reduction in DW energies with increasing Sc concentration is associated with the relief of volumetric strain in the DW structure. Although DW formation increases the internal strain, increasing Sc concentration helps  to accommodate the strain around the Al sites, leading to a reduction in the overall internal volumetric strain.

Our electronic structure calculations show that Sc incorporation reduces the band gap of the MD  structure of Al$_{1-x}$Sc$_x$N. This reduction is associated with the structural evolution from the WZ phase toward the HX phase with increasing Sc concentration, as reflected in the decreasing $c/a$ ratio and polarization. This trend is consistent with the lower band gap of the nonpolar HX structure compared with that of the tetrahedrally coordinated structure for both hexagonal AlN and ScN. The formation of $(10\bar{1}0)$-oriented DWs further reduces the band gap compared with the MD structure. This additional reduction is associated with the significant local distortion of the WZ geometry at the DW, where one of the Al/Sc–N bond angles approaches 90$^\circ$, resembling the local bonding geometry of the HX phase. These structural modifications at the DW regions lead to an upward shift of the VBM relative to the MD regions, indicating that the band-gap reduction upon DW formation is primarily VBM-driven.

The $(10\bar{1}0)$-oriented DW migration calculations involves the sequential switching of Al/Sc-N chains along the polar direction, with each switching event producing a metastable structure. The energy barrier for the $(10\bar{1}0)$-oriented DW migration along [$10\bar{1}0$] decreases with the increasing of Sc concentration, as shown in our CI-NEB calculations. We also find that the energy barrier for the switching of an individual Al/Sc-N chain decreases as the number of Sc atoms in that chain increases. This suggests that chains containing more Sc atoms may require a lower coercive field to switch. The metastable states formed during the sequential switching of individual chains may also provide a basis for exploring neuromorphic computing applications in Al$_{1-x}$Sc$_x$N.

\begin{acknowledgments}
This work was primarily supported by the U.S. Department of Energy through Award No. DE-SC0025479. This work used computational resources provided by the Arkansas High Performance Computing Center, which is funded through multiple National Science Foundation grants and the Arkansas Economic Development Commission.
\end{acknowledgments}

\section{Conflicts of Interest}
The authors have no conflicts of interest.

\section{Data Availability Statement}
All supporting data of this study are available from the corresponding authors upon request.

\bibliography{AlScN_DW}
\end{document}



\title{Supplementary Material for \textquotedblleft Electronic Properties, Energetics, and Migration of Neutral $180^\circ$ Domain Walls in Al$_{1-x}$Sc$_{x}$N \textquotedblright}

\author{Atanu Paul}
\affiliation{Smart Ferroic Materials Center, Physics Department and Institute for Nanoscience and Engineering, University of Arkansas, Fayetteville, Arkansas 72701, USA}

\author{Laurent Bellaiche}
\affiliation{Smart Ferroic Materials Center, Physics Department and Institute for Nanoscience and Engineering, University of Arkansas, Fayetteville, Arkansas 72701, USA}
\affiliation{Department of Materials Science and Engineering, Tel Aviv University, Ramat Aviv, Tel Aviv 6997801, Israel}%

\author{R. Arras}
 \affiliation{ 
\href{https://ror.org/01ahyrz84}{Université de Toulouse}, CNRS, \href{https://ror.org/03kwnqq69}{CEMES}, Toulouse, France}%

\author{Charles Paillard}
\affiliation{Smart Ferroic Materials Center, Physics Department and Institute for Nanoscience and Engineering, University of Arkansas, Fayetteville, Arkansas 72701, USA}

\date{\today}

\maketitle

\section{\((11\bar{2}0)\)-orientation DW structure}
\begin{figure}[t]
\includegraphics[width=15.5cm]{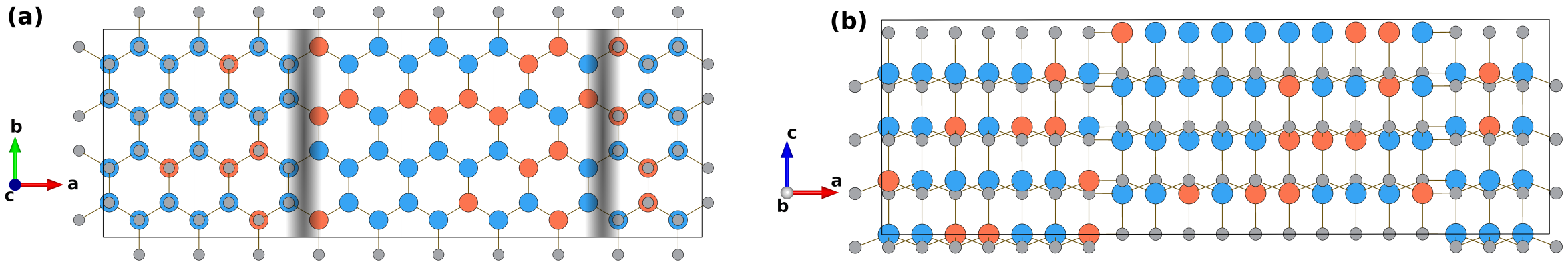}
\caption{\label{Fig1_DW_other}
Schematic of the Al$_{1-x}$Sc$_{x}$N DW structure for the \((11\bar{2}0)\)-orientation projected along the (a) $c$-axis and (b) $b$-axis. DWs are indicated by black shading in (a).}
\end{figure}

Figure~S\ref{Fig1_DW_other} shows a schematic of the \((11\bar{2}0)\)-oriented DW structure of Al$_{1-x}$Sc$_{x}$N.

\section{Wigner-Seitz volumetric strain contributions from A\lowercase{l} and S\lowercase{c} sites}

\begin{figure}[t]
\includegraphics[width=11.0cm]{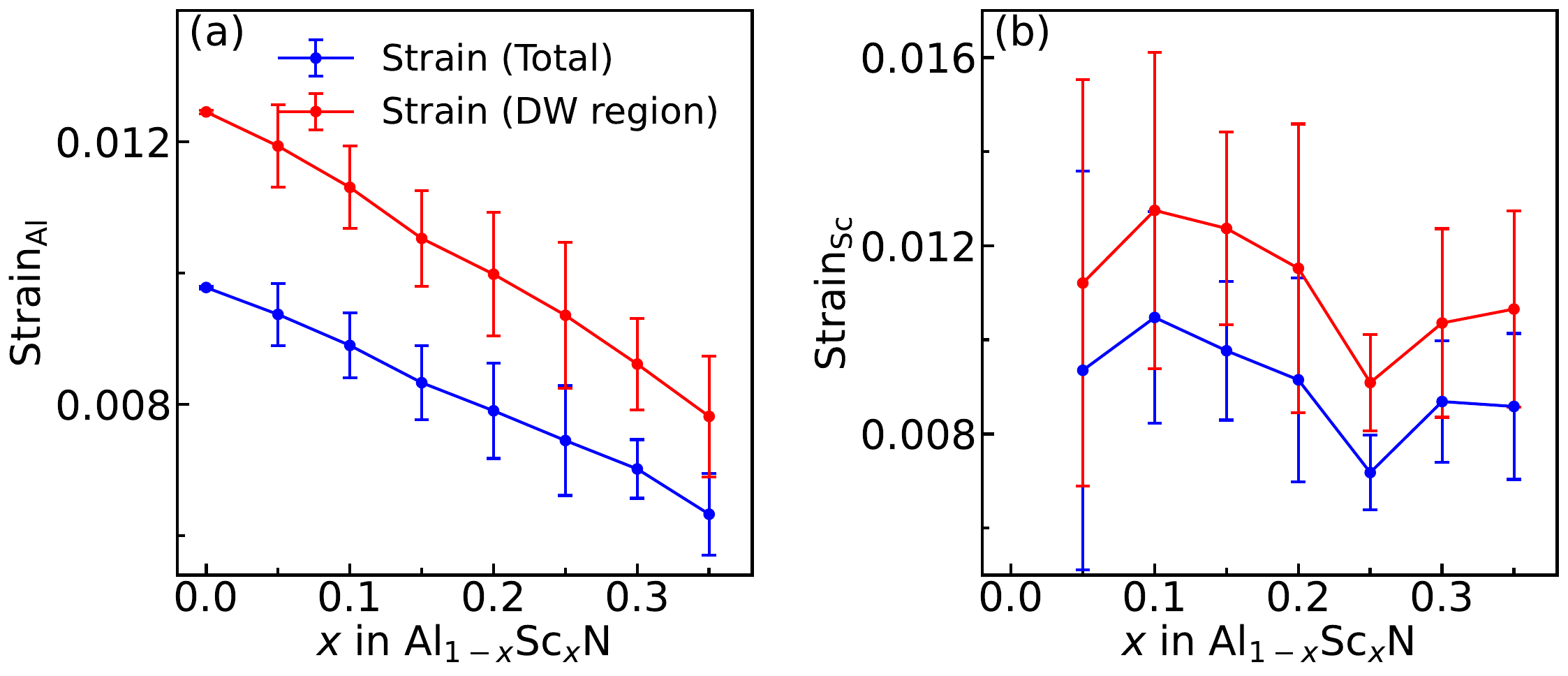}
\caption{\label{Fig1_strain} Wigner–Seitz volumetric strain in the unit cell contributed by the (a) Al and (b) Sc sites, considering all sites within the unit cell (blue) and the sites located around the DW (red).
}
\end{figure}

Following the procedure described in the main text, the WS volumetric strain contributions from Al and Sc sites were calculated separately. The RMS volumetric strain contributions were then calculated as

\begin{equation}
\varepsilon_{\mathrm{Al}} =
\sqrt{\frac{1}{l_{\mathrm{Al}}}
\sum_{l=1}^{l_{\mathrm{Al}}}\varepsilon_l^2},
\end{equation}

and

\begin{equation}
\varepsilon_{\mathrm{Sc}} =
\sqrt{\frac{1}{l_{\mathrm{Sc}}}
\sum_{l=1}^{l_{\mathrm{Sc}}}\varepsilon_l^2},
\end{equation}

where \(l_{\mathrm{Al}}\) and \(l_{\mathrm{Sc}}\) denote the total numbers of layers  contributing to the root-mean-square volumetric strain containing Al and Sc sites, respectively.

Figures~S\ref{Fig1_strain}(a) and (b) show the volumetric strain contributions from Al and Sc sites, respectively, as a function of Sc concentration in Al$_{1-x}$Sc$_x$N. Both the volumetric strain in the unit cell and that within the DW region are considered. The volumetric strain contribution from Al sites decreases systematically with the increasing of Sc concentration, with larger values in the DW region than in the unit cell. In contrast, the volumetric strain contribution from Sc sites does not show a clear concentration-dependent trend and exhibits a larger standard deviation over the range of Sc concentrations considered in this work. This larger variation may be related to the smaller number of Sc-containing layers, particularly at lower Sc concentrations, which makes the calculated average and standard deviation more sensitive. Furthermore, since we consider only one SQS configuration at each Sc concentration, the arrangement of Sc atoms may affect their local atomic environments, structural relaxations, and contributions to the volumetric strain. 

\section{Lattice parameters, Axial ratio ($c/a$) and polarization of the wurtzite monodomain structure}

\begin{figure}[t]
\includegraphics[width=15.0cm]{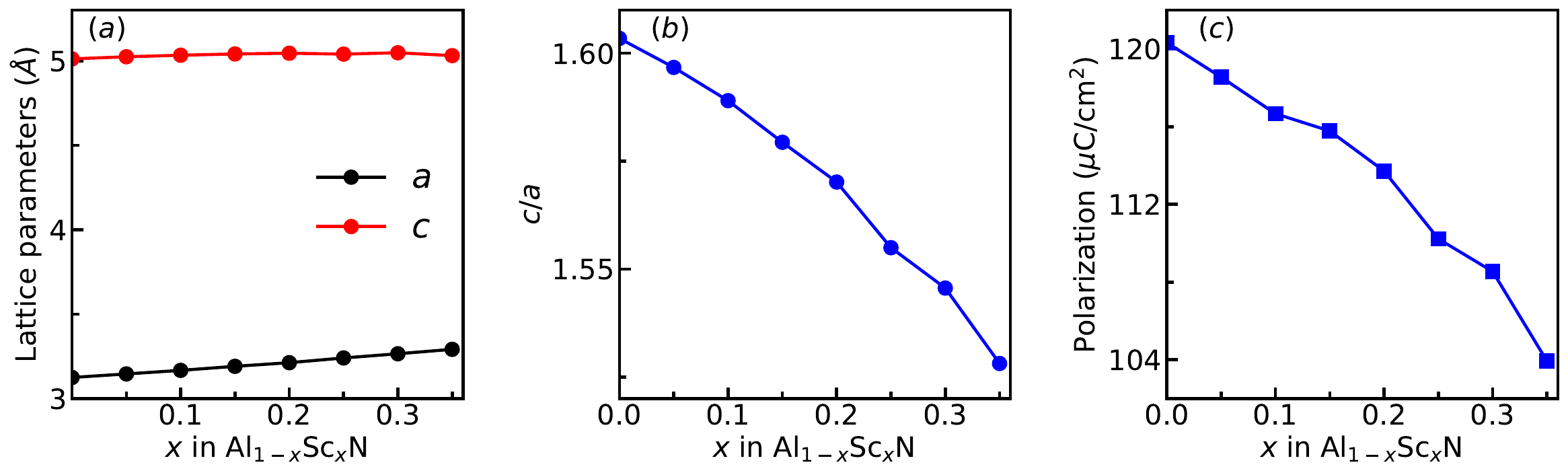}
\caption{\label{Fig_axial_P} (a) Lattice parameters, (b) axial ratio ($c/a$), and (c) polarization of the wurtzite monodomain structure with Sc-concentration.}
\end{figure}

The calculated lattice parameters and axial ratio ($c/a$) of the SQS monodomain structures as a function of Sc concentration are shown in Figs.~S\ref{Fig_axial_P}(a) and (b), respectively. The total polarization of the SQS monodomain structures as a function of Sc concentration is shown in Fig.~S\ref{Fig_axial_P}(b).

\section{Partial Density of States of A\lowercase{l}N in the H5 and WZ Phases and S\lowercase{c}N in the H5 and $r$-WZ Phases}

\begin{figure}[t]
\includegraphics[width=16.0cm]{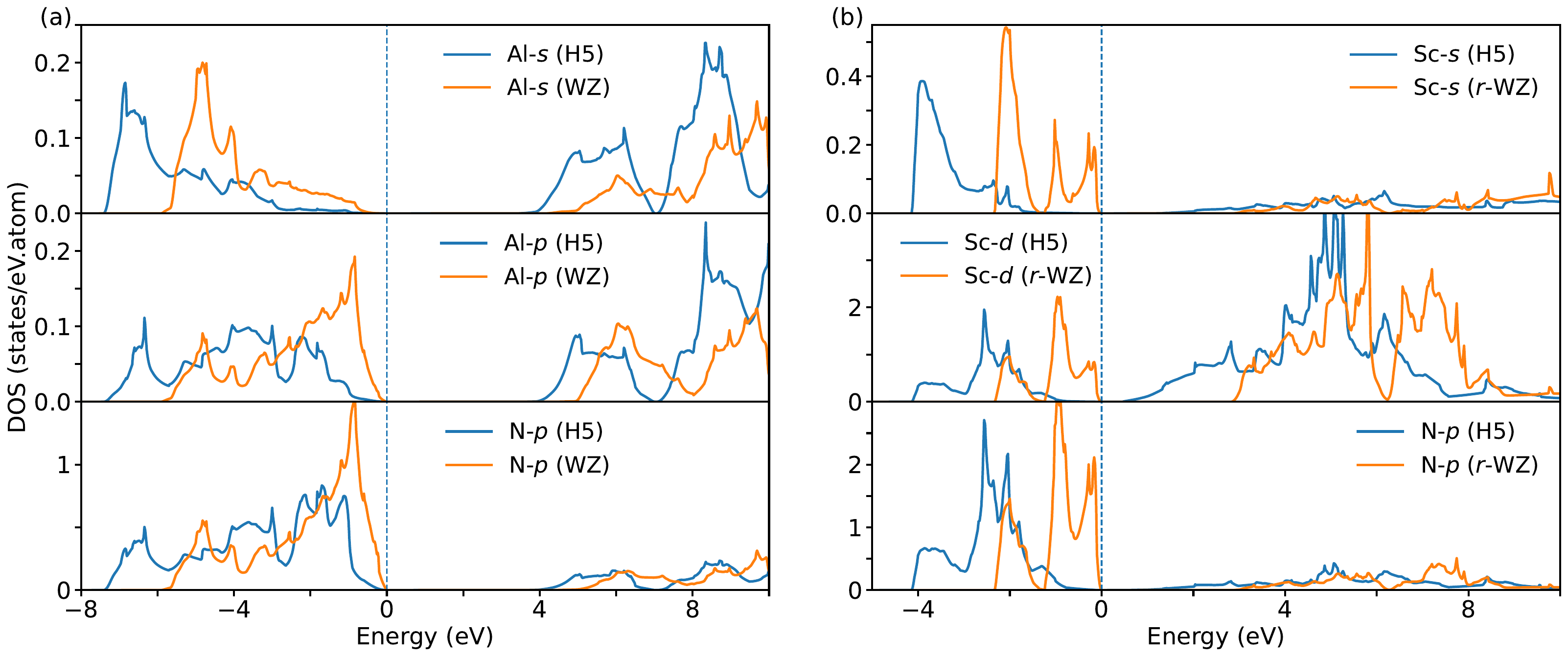}
\caption{\label{Fig_dos} Partial density of states of (a) AlN and (b) ScN. For AlN, the top, middle, and bottom panels show the Al-$s$, Al-$p$, and N-$p$ states, respectively, for the H5 and WZ structures. For ScN, the top, middle, and bottom panels show the Sc-$s$, Sc-$d$, and N-$p$ states, respectively, for the H5 and $r$-WZ structures.
 }
\end{figure}

To understand the electronic states that control the band gap in Al$_{1-x}$Sc$_{x}$N, we have calculated the partial densities of states (PDOS) of Al-$s$, Al-$p$, and N-$p$ orbitals in the nonpolar H5 and polar WZ phases of AlN, and those of Sc-$s$, Sc-$d$, and N-$p$ orbitals in the nonpolar H5 and $r$-WZ phases of ScN, as shown in Figs.~S\ref{Fig_dos}(a) and (b), respectively. 

\section{Schematic of DW migration}

\begin{figure}[t]
\includegraphics[width=15.5cm]{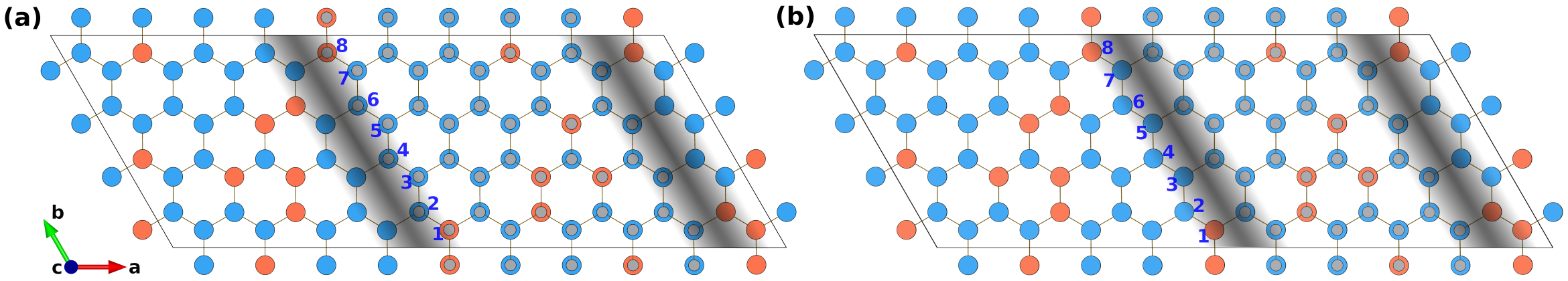}
\caption{\label{Fig1_DW_migration}
Schematic of the Al$_{1-x}$Sc$_{x}$N DW structure projected along the $c$-axis. (a) Initial DW structure with zero net polarization, where the chains along the $c$-axis are numbered 1–8. (b) DW structure after migration. The  \((10\bar{1}0)\)-oriented DWs are indicated by black shading.}
\end{figure}

Figure~S\ref{Fig1_DW_migration} shows a schematic of the \((10\bar{1}0)\)-oriented DW migration considered in this work. Figure~S\ref{Fig1_DW_migration}(a) shows a \((10\bar{1}0)\)-oriented DW structure containing equal numbers of A-polar (Al/Sc) and N-polar dipoles, resulting in zero net polarization. The migration of the $(10\bar{1}0)$ DW plane is achieved by sequentially switching the individual chains formed by Al--N and Sc--N along the $c$-axis, one by one, as indicated by the numbers 1–8 in Fig.~S\ref{Fig1_DW_migration}(a). The new DW position after migration is shown in Fig.~S\ref{Fig1_DW_migration}(b).

\section{Born effective charges of the SQS structures}
\begin{figure}[t]
\includegraphics[width=6.0cm]{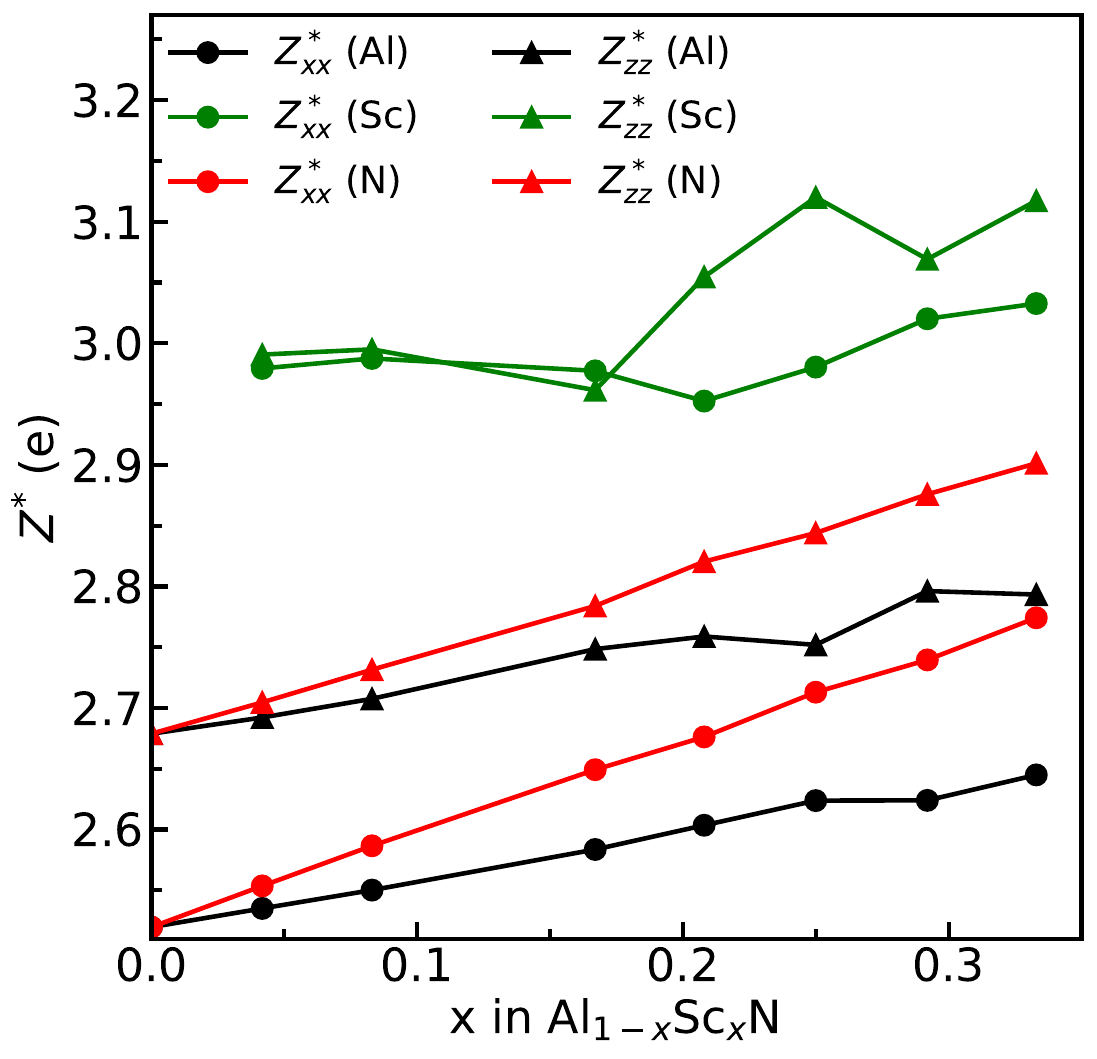}
\caption{\label{Fig1_wz_Born}
Born effective charges of Al$_{1-x}$Sc$_{x}$N as a function of Sc concentration. The absolute values of the Born effective charges of N are shown.}
\end{figure}

The calculated Born effective charges of Al, Sc, N in Al$_{1-x}$Sc$_{x}$N at each Sc concentration as considered for the calculation of polarization in this work, as shown in Fig.~S\ref{Fig1_wz_Born}.

\section{Partial Density of States in Domain-Wall and Monodomain Regions at Different S\lowercase{c} Concentrations}

\begin{figure}[t]
\includegraphics[width=11.0cm]{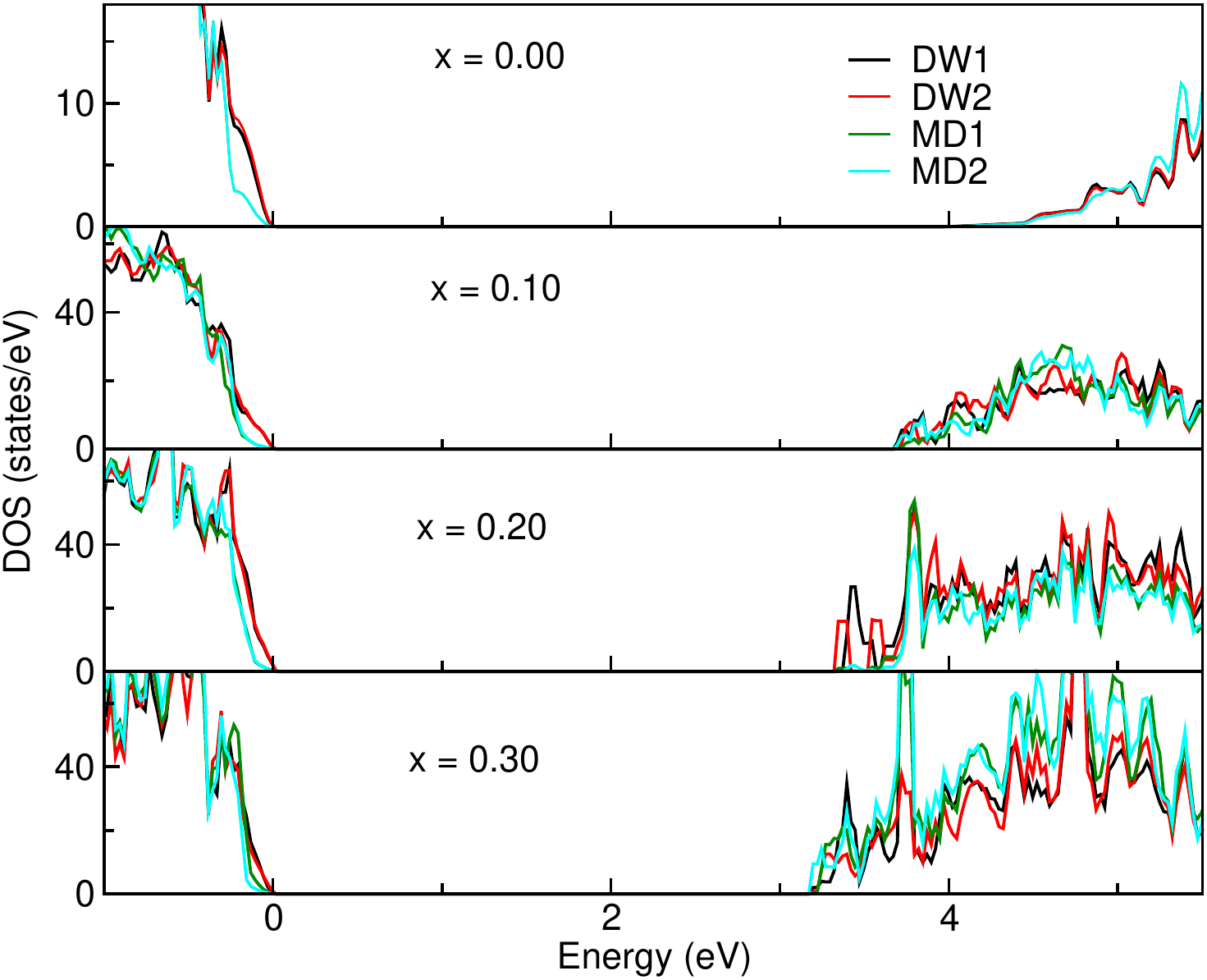}
\caption{\label{Fig1_MD_DW_PDOS} Projected density of states (PDOS) for the two DW (DW1 and DW2) and two MD (MD1 and MD2) regions in Al$_{1-x}$Sc$_x$N domain-wall structures at $x$ = 0.00, 0.10, 0.20, and 0.30. The Fermi level is set to zero.
}
\end{figure}

To understand whether the MD or DW regions control the band gap of the DW structures, we calculated the projected density of states (PDOS) for the two DW regions and two MD regions in the DW structures at Sc concentrations of $x = 0.00$, 0.10, 0.20, and 0.30, as shown in Fig.~S\ref{Fig1_MD_DW_PDOS}. Since each DW structure contains two DWs separating two MD regions, we analyzed the two DW regions separately and refer to them as DW1 and DW2. Similarly, the two MD regions are referred to as MD1 and MD2. For each region, we considered four layers and calculated the corresponding PDOS. For all Sc concentrations, the VBM states in both DW regions are closer to the Fermi level than those in either MD region, indicating a stronger contribution from the DW regions to the VBM. A similar trend is observed for the CBM at $x = 0.00$, 0.10, and 0.20, where the CBM states have larger contributions from both DW regions and are closer to the Fermi level than those from the MD regions. However, at $x = 0.30$, the CBM states receive contributions from both the DW and MD regions. This may be because Sc atoms are more likely to have neighboring Sc atoms at higher Sc concentrations, which can enhance the interaction between Sc-$d$ states in the DW and MD regions, potentially mediated by N-$p$ states. Consistent with this interpretation, the CBM charge-density plot shows that the corresponding charge density is distributed across both the DW and MD regions (see Fig.~S\ref{Fig1_charge}(b)).

\section{Charge density corresponding to the VBM and CBM for $x$ = 0.30}
\begin{figure}[t]
\includegraphics[width=16.0cm]{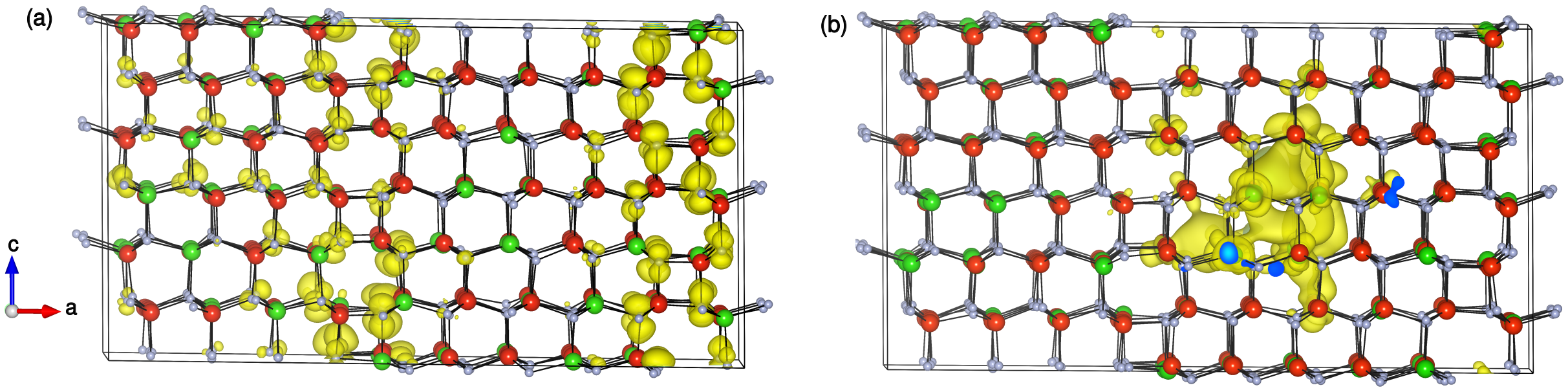}
\caption{\label{Fig1_charge}
Al$_{1-x}$Sc$_{x}$N (x = 0.30): Charge densities corresponding to the (a) highest occupied valence band and (b) lowest unoccupied conduction band. Al, Sc, N sites are in red, green, white, respectively.}
\end{figure}

To investigate the electronic states near the valence-band maximum (VBM) and conduction-band minimum (CBM), we calculated their corresponding charge densities for Al$_{1-x}$Sc$_x$N at $x=0.30$, as shown in Fig.~S\ref{Fig1_charge}. The VBM charge density is primarily distributed over the N atoms surrounding the DW, as indicated by the $p$-orbital-shaped lobes on the N sites (see Fig.~S\ref{Fig1_charge} (a)). In contrast, the CBM charge density is mainly contributed by the Sc atoms surrounding the DW, as indicated by the $d$-orbital-shaped lobes on the Sc sites (see Fig.~S\ref{Fig1_charge} (b)).

\bibliography{}